\documentclass[aps,pra,preprint,superscriptaddress,nofootinbib]{revtex4-1}
\usepackage{amsmath}
\usepackage{amssymb}
\usepackage{amsthm}
\usepackage{graphicx}
\usepackage{bm}
\usepackage{xcolor}
\usepackage{hyperref}
\hypersetup{colorlinks=true,citecolor=blue,linkcolor=blue,urlcolor=blue}

\newtheorem{theorem}{Theorem}
\newtheorem{lemma}[theorem]{Lemma}
\newtheorem{proposition}[theorem]{Proposition}
\newtheorem{corollary}[theorem]{Corollary}
\theoremstyle{definition}

\newcommand{\Ev}{\mathcal{E}}
\newcommand{\Odd}{\mathcal{O}}
\newcommand{\br}{\mathbf{r}}
\newcommand{\bs}{\mathbf{s}}
\newcommand{\ba}{\vec{a}}

\begin{document}

\title{The single-particle coherence witness in networks:\\
exact classical bound and product-branch hierarchy}
\author{Yang Xiang}
\email{xiangyang@vip.henu.edu.cn}
\affiliation{School of Physics and Electronics, Henan University, Kaifeng, Henan 475004, China}

\begin{abstract}
In a recent Letter [Phys.\ Rev.\ Lett.\ \textbf{133}, 230201 (2024)],
Bibak, Del~Santo, and Daki\'c introduced a nonlinear witness \(C_n\) of
quantum coherence in an \(n\)-party network of independent single-particle sources
without inputs, showed numerically that its classical maximum is \(1/4\) for \(n\le10\), and
conjectured that this holds for all \(n\). We prove the conjecture
analytically. The proof rests on an exact identity that expresses \(C_n\) as
a multilinear function of \(2n\) local bias parameters, together with the
vertex-extremum property of multilinear functions on a hypercube. We also
give the complete equality condition. We then show that the witness counts
product branches: an \(m\)-branch classical model satisfies
\(C_n\le\frac12(1-1/m)\), while the postselected quantum distribution is
exactly the equal-weight \(m=2^{n-1}\) model. The quantum-classical gap
is therefore a branch-count gap: for \(n\ge3\), the gap exists
as long as \(m<2^{n-1}\). Finally, we relate \(C_n\) to the CHSH operator \(S_2\) and the
Svetlichny operator \(S_N\). All three are multilinear, but their
variables differ, since the responses of \(S_2\) and \(S_N\) are
already vertex-valued, whereas the biases of \(C_n\) are continuous
and require the vertex-extremum reduction. Although the extremum of
each function is attained at a vertex, determining its value is a
separate and nontrivial problem for each. The local-hidden-variable
bound of \(S_2\) is the well-known value
\(2\), and we show that the corresponding bound for \(S_N\) is
\(2^{\lceil N/2\rceil}\).
\end{abstract}

\maketitle

\section{Introduction}

Quantum coherence---the superposition of a quantum state over a chosen reference basis---is the origin of interference phenomena and the fundamental resource underlying a wide range of quantum information processing advantages.
A formal resource theory of coherence, with axiomatically well-defined
measures, was established by Baumgratz, Cramer, and Plenio~\cite{Baumgratz2014},
and has since been applied to tasks ranging from quantum metrology
\cite{Lecamwasam2024} to quantum thermodynamics~\cite{Sung2026} and quantum communication
\cite{Streltsov2017}.
The power of coherent superposition has been exploited to achieve tasks
fundamentally unattainable in classical scenarios, such as secure
cryptography~\cite{BennettBrassard}, algorithms with exponential
speedup~\cite{Shor}, an advantage in communication tasks based on the
superposition of the order~\cite{Feix2015}, an exponential saving of
communication complexity from the superposition of the
direction~\cite{AllardGuerin2016}, two-way communication with a single
quantum particle~\cite{DelSanto2018}, enhanced information acquisition
speed~\cite{Horvat2021b}, and access to information via quantum
indistinguishability~\cite{Horvat2023}.
In standard interferometric settings, coherence is complementary to
which-path information, and quantitative complementarity relations have been
derived for both multi-path and multi-source architectures
\cite{Bagan2016,Jiang2026,Liu2025}.

Detecting quantum coherence, however, requires indirect measurements that
reveal interference phenomena. Formally, while classical probabilities add
directly, quantum probabilities correspond to the modulus square of added
amplitudes; to see interference, one must let the amplitudes of different
paths overlap, and to verify that this has happened one must compare the
counts obtained in different path configurations. The double-slit experiment
(or a Mach--Zehnder interferometer) is the
paradigmatic example: one must compare the counts recorded when only one slit
is open, when only the other is open, and when both are open.
Labeling by $0$ or $1$ whether a
given slit is closed or open, these configurations correspond to $01$, $10$,
and $11$, and the interference term is
$I:=\sum_{i,j=0}^{1}(-1)^{i\oplus j}p_{ij}$, where $p_{ij}$ is the
conditional probability to detect the particle at a given location on the
screen in configuration $ij$ (the configuration $00$, with both slits
closed, gives $p_{00}=0$ and is included only for symmetry). For classical particles $I=0$, while in quantum mechanics $I$ can be
non-zero. The non-zero value follows from the quadratic relation between
amplitudes and probabilities; its higher-order analogues are the subject of
quantum measure theory~\cite{Sorkin1994,Dakic2014}.
The same logic underlies other standard tests of quantum mechanics. Bell
tests of nonlocality~\cite{Brunner2014} and tests of contextuality also
require switching between incompatible measurement settings, and so does the
verification of coherence by tuning the interferometric
phase~\cite{Horvat2021a,DelSanto2020,Machado2024}. In all these cases the input---the
choice of configuration or setting---is an essential part of the test, and
the observed statistics cannot be interpreted without it.

A conceptually distinct line of research investigates whether this requirement
can be relaxed. This line studies coherence and nonlocality in networks with
independent sources~\cite{Tavakoli2022,Geng2025}.
In particular, the triangle network has attracted attention
as a platform for genuine network nonlocality without inputs \cite{Renou2019}.
Recent works have shown that nonlocality can be detected in such networks without
changing the measurement settings, at the cost of assuming independence of
the sources~\cite{Boreiri2023,Sekatski2023,Meskine2025}. Building on this framework,
Bibak, Del~Santo, and Daki\'c recently proposed a single-particle coherence
witness in an $n$-party ring network that requires no change of measurement
settings or inputs \cite{Bibak2024}. This is in sharp contrast to standard
interference experiments, where observing coherence requires comparing
incompatible configurations (e.g., open vs. closed slits, or different
phase-shifter settings).

The central quantitative result of Ref.~\cite{Bibak2024} is a nonlinear
witness $C_n$ whose classical maximum was found numerically to be $1/4$ for
$n$ up to $10$, with a conjecture that the bound holds for all $n$. The
quantum value $C_n^Q = \frac12 - 2^{-n}$ exceeds $1/4$ for all $n\ge 3$,
demonstrating a genuine quantum advantage that grows with network size.

In this paper we prove the conjecture analytically. We derive an exact
closed-form expression for $C_n$ in terms of local bias parameters, show
that the resulting function is multilinear on a hypercube, and therefore
attains its extrema at the vertices. Evaluating the vertex maximum then
yields \(|C_n|\le 1/4\) for all \(n\ge 2\), with equality attainable; the
exact identity also allows us to characterize the full set of saturating
classical distributions.

We go one step further. The classical model of Ref.~\cite{Bibak2024} is a
mixture of two product branches, corresponding to the two ways in which the
sources can send their particles around the ring (all clockwise or all
counterclockwise); these are the only configurations that survive the
postselection of one particle per party. We show in Sec.~\ref{sec:branches}
that the value of \(C_n\) is governed solely by how many product branches the
model may use: an \(m\)-branch mixture is bounded by \(\frac12(1-1/m)\) and
can approach the quantum value as \(m\) grows, while the postselected quantum
distribution is uniform over the \(2^{n-1}\) even-parity outcomes. Since each
even-parity outcome is a deterministic product distribution, the quantum
distribution is exactly the equal-weight mixture of \(2^{n-1}\) product
branches. The quantum advantage is thus a branch-count advantage, and the
case \(n=2\)---where no advantage exists---is the boundary case
\(m_Q=m_{\mathrm{cl}}=2\).
Finally, Sec.~\ref{sec:related} relates the
witness to the CHSH and Svetlichny operators of nonlocality theory. All
three are multilinear, but the responses of \(S_2\) and \(S_N\) are
already vertex-valued, whereas the biases of \(C_n\) are continuous and
must be reduced to vertices by the lemma of Sec.~\ref{sec:lemma}; the
corresponding local-hidden-variable bounds are \(2\),
\(2^{\lceil N/2\rceil}\), and \(1/4\).

\section{Model and definitions}

The model we analyze is the one introduced in Ref.~\cite{Bibak2024}. It
consists of $n$ parties arranged on a ring, with each pair of neighboring
parties sharing an independent source that emits a single information
carrier. We postselect on the event that each party receives exactly one
particle. Under the independent-source assumption, the classical joint
output distribution takes the form of a convex mixture of two product
distributions:
\begin{equation}\label{eq:pcl}
p(a_1,\ldots,a_n)
= \gamma \prod_{i=1}^{n} p_i(a_i)
+ (1-\gamma)\prod_{i=1}^{n} q_i(a_i),
\qquad a_i\in\{0,1\},
\end{equation}
where $\gamma\in[0,1]$ is the weight of the clockwise configuration,
and $p_i$, $q_i$ are the output distributions of party $i$ conditioned on
the clockwise and counterclockwise source configurations, respectively.
We treat $\gamma$ as a free parameter, so the bounds derived below apply
to every instance of the model.

Let $\Ev = \{\ba : |\ba| \text{ even}\}$ and
$\Odd = \{\ba : |\ba| \text{ odd}\}$, where $|\ba| = \sum_i a_i$ denotes
the Hamming weight. In Ref.~\cite{Bibak2024}, the witness is defined
as the difference between the sum of probability products over all ordered
pairs of distinct even-parity outcomes and the corresponding sum over
odd-parity outcomes, with a prefactor $1/2$ that compensates the double
counting of the ordered pairs:
\begin{equation}\label{eq:Cn}
C_n
= \frac{1}{2}\left|\sum_{\substack{\vec A,\vec A'\in\Ev\\ \vec A'\neq\vec A}}
p(\vec A)p(\vec A')
- \sum_{\substack{\vec B,\vec B'\in\Odd\\ \vec B'\neq\vec B}}
p(\vec B)p(\vec B')\right|.
\end{equation}

For the quantum protocol with balanced single-particle
superpositions and 50/50 beam splitters, Ref.~\cite{Bibak2024} shows that
the postselected distribution is uniform over all $2^{n-1}$ even-parity
outcomes, each with probability $2^{-(n-1)}$. The ordered-pair sum over
even-parity outcomes is therefore
$2^{n-1}(2^{n-1}-1)\,(2^{-(n-1)})^2$, and the odd-parity sum vanishes, so
\begin{equation}\label{eq:quantum}
C_n^Q
= \frac12\cdot 2^{n-1}(2^{n-1}-1)\left(2^{-(n-1)}\right)^2
= \frac12 - 2^{-n}.
\end{equation}

\section{Exact evaluation of $C_n$ for the classical model}\label{sec:exact}

For each party $i$, define the bias parameters
\begin{equation}\label{eq:bias}
r_i := p_i(0)-p_i(1) = 2p_i(0)-1,
\qquad
s_i := q_i(0)-q_i(1) = 2q_i(0)-1 .
\end{equation}
Since $p_i$ and $q_i$ are probability distributions, $r_i,s_i\in[-1,1]$.
We write $\br = (r_1,\ldots,r_n)$ and $\bs = (s_1,\ldots,s_n)$.

A key identity for product distributions is the parity sum formula:
for any product distribution $u(\ba) = \prod_i u_i(a_i)$,
\begin{equation}\label{eq:parity}
\sum_{\ba}(-1)^{|\ba|}u(\ba)
= \prod_{i=1}^{n}\bigl(u_i(0)-u_i(1)\bigr).
\end{equation}
Applying this to $u=p$ and $u=q$ in \eqref{eq:pcl} gives
\begin{equation}\label{eq:EminusO}
E-O
:= \sum_{\ba}(-1)^{|\ba|}p(\ba)
= \gamma \prod_i r_i + (1-\gamma)\prod_i s_i ,
\end{equation}
where $E = \sum_{\ba\in\Ev} p(\ba)$ and $O = \sum_{\ba\in\Odd} p(\ba)$.
Since $p$ is normalized, $E+O=1$, hence
\begin{equation}\label{eq:E2minusO2}
E^2-O^2 = (E-O)(E+O) = E-O .
\end{equation}

Now $C_n$ can be expressed as
\begin{equation}\label{eq:Cnrewrite}
C_n
= \frac12\left|(E^2-O^2)
- \sum_{\ba}(-1)^{|\ba|}p(\ba)^2\right|=\frac12\left|(E-O)
- \sum_{\ba}(-1)^{|\ba|}p(\ba)^2\right|.
\end{equation}

Next we evaluate the diagonal contribution $\sum_{\ba}(-1)^{|\ba|}p(\ba)^2$. From \eqref{eq:pcl},
\begin{align}
p(\ba)^2
&= \gamma^2 \prod_i p_i(a_i)^2
+ (1-\gamma)^2 \prod_i q_i(a_i)^2 \notag\\
&\quad + 2\gamma(1-\gamma)\prod_i p_i(a_i)q_i(a_i).
\end{align}
Applying \eqref{eq:parity} to each term, and using the identities
$p_i(0)^2-p_i(1)^2 = p_i(0)-p_i(1) = r_i$, $q_i(0)^2-q_i(1)^2 = q_i(0)-q_i(1) = s_i$ and
$p_i(0)q_i(0)-p_i(1)q_i(1) = (r_i+s_i)/2$ (all relying on the normalization
$p_i(0)+p_i(1)=q_i(0)+q_i(1)=1$), we obtain
\begin{equation}\label{eq:diag}
\sum_{\ba}(-1)^{|\ba|}p(\ba)^2
= \gamma^2 \prod_i r_i
+ (1-\gamma)^2 \prod_i s_i
+ 2\gamma(1-\gamma)\prod_i \frac{r_i+s_i}{2}.
\end{equation}

Substituting \eqref{eq:EminusO} and \eqref{eq:diag} into
\eqref{eq:Cnrewrite} leaves the exact identity
\begin{equation}\label{eq:Cnexact}
\boxed{
C_n
= \frac{\gamma(1-\gamma)}{2}
\left|
\prod_{i=1}^{n} r_i
+ \prod_{i=1}^{n} s_i
- 2\prod_{i=1}^{n}\frac{r_i+s_i}{2}
\right|.
}
\end{equation}
This holds for any classical distribution of the form \eqref{eq:pcl},
without approximation.

\section{The multilinear lemma and the classical bound}\label{sec:lemma}

\begin{lemma}\label{lem:multi}
Let $h:[-1,1]^{N}\to\mathbb{R}$ be multilinear, i.e.,
affine in each variable separately. Then $h$ attains its maximum and minimum on the hypercube
$[-1,1]^{N}$ at vertices, i.e.\ at points with each variable in $\{-1,1\}$.
\end{lemma}

\begin{proof}
Fix all variables except one, say $t\in[-1,1]$. Since $h$ is affine in $t$,
$h(t)\le \max\{h(-1),h(1)\}$. Repeating this argument for each variable in
turn gives the claim.
\end{proof}

Define
\begin{equation}\label{eq:g}
g(\br,\bs)
:= \prod_{i=1}^{n} r_i
+ \prod_{i=1}^{n} s_i
- 2\prod_{i=1}^{n}\frac{r_i+s_i}{2}.
\end{equation}
Then, by \eqref{eq:Cnexact},
$C_n = \frac{\gamma(1-\gamma)}{2}\left| g(\br,\bs)\right|$.
The function $g$ is multilinear in the $2n$ variables
$r_1,\ldots,r_n$ and $s_1,\ldots,s_n$, since each variable appears at most to
first order in every product term.

\begin{lemma}\label{lem:gbound}
For all $r_i,s_i\in[-1,1]$,
\begin{equation}
|g(\br,\bs)|\le 2 .
\end{equation}
\end{lemma}

\begin{proof}
By Lemma~\ref{lem:multi} it suffices to check vertices
$r_i,s_i\in\{-1,1\}$. Let
\begin{equation}
k := \#\{i : r_i\ne s_i\}.
\end{equation}
If $k=0$, then $r_i=s_i$ for all $i$, so
$\prod_i (r_i+s_i)/2 = \prod_i r_i = \prod_i s_i$, and $g=0$.
If $k\ge 1$, then at least one factor $(r_i+s_i)/2$ vanishes, so
$\prod_i (r_i+s_i)/2=0$, and
\begin{equation}
g = \prod_i r_i + \prod_i s_i \in [-2,2].
\end{equation}
In both cases $|g|\le 2$.
\end{proof}

We can now state and prove the main result.

\begin{theorem}\label{thm:main}
For every $n\ge 2$ and every classical distribution of the form
\eqref{eq:pcl},
\begin{equation}
C_n\le \frac14 .
\end{equation}
Moreover, the bound is tight: $C_n = 1/4$ is attainable for every $n\ge 2$.
\end{theorem}

\begin{proof}
From \eqref{eq:Cnexact} and Lemma~\ref{lem:gbound},
\begin{equation}\label{eq:bound}
C_n
= \frac{\gamma(1-\gamma)}{2}\,|g(\br,\bs)|
\le \frac{\gamma(1-\gamma)}{2}\cdot 2
= \gamma(1-\gamma)
\le \frac14 ,
\end{equation}
where the last inequality uses $\gamma(1-\gamma)\le 1/4$ for
$\gamma\in[0,1]$, saturated at $\gamma=1/2$.

To show tightness, take $\gamma=1/2$ and choose
$r_i,s_i\in\{-1,1\}$ such that
$\prod_i r_i = \prod_i s_i = 1$ and $r_j\ne s_j$ for at least one $j$.
For example, for any $n\ge 2$ take $\br=(1,1,\dots,1)$ and
$\bs=(-1,-1,1,\dots,1)$ (the first two coordinates flipped to $-1$,
the rest equal to $+1$). Then $\prod_i r_i = 1$,
$\prod_i s_i = (-1)\cdot(-1)\cdot 1\cdots 1 = 1$,
and the first factor $(r_1+s_1)/2 = 0$, so
$\prod_i (r_i+s_i)/2 = 0$. Hence $g=2$, and
\begin{equation}
C_n = \frac{1/4}{2}\cdot 2 = \frac14 .
\end{equation}
For $n=3$ this reproduces, up to a permutation of the parties, the
maximally violating example of Ref.~\cite{Bibak2024}, which assigns
$p(0,0,0)=p(1,0,1)=1/2$; for $n=2$ the choice
$\br=(1,1)$, $\bs=(-1,-1)$ similarly yields $C_2=1/4$.
\end{proof}

\section{Equality condition and quantum-classical gap}
\label{sec:equality}

From \eqref{eq:bound}, equality $C_n=1/4$ requires both $\gamma=1/2$ and
$|g(\br,\bs)|=2$. We now give a complete characterization.

\begin{proposition}\label{prop:equality}
$|g(\br,\bs)|=2$ if and only if the following three conditions hold
simultaneously:
\begin{enumerate}
\item[(i)] $r_i,s_i\in\{-1,1\}$ for all $i$ (i.e.\ $(\br,\bs)$ is a vertex
of the hypercube);
\item[(ii)] $\prod_{i} r_i = \prod_{i} s_i \in\{-1,1\}$ (the two products
have the same sign);
\item[(iii)] $k := \#\{i : r_i\ne s_i\}\ge 1$ (at least one coordinate
differs).
\end{enumerate}
In that case $g=2\prod_i r_i$, so $g=+2$ when both products equal $+1$ and
$g=-2$ when both equal $-1$.
\end{proposition}

\begin{proof}
($\Leftarrow$) If (i)--(iii) hold, then some factor $(r_j+s_j)/2$ vanishes,
so $M:=\prod_i (r_i+s_i)/2=0$. By (ii), $P:=\prod_i r_i$ and
$S:=\prod_i s_i$ satisfy $P=S=\pm1$. Hence $g=P+S-2M=\pm2$.

($\Rightarrow$) Suppose $g(\br,\bs)=2$; the case $g(\br,\bs)=-2$ is analogous and yields
$P=S=-1$ instead of $P=S=+1$.
We first show that $(\br,\bs)$ must be a vertex. Assume, to the contrary,
that some coordinate lies in the interior, say $r_1\in(-1,1)$. Since
$g\le 2$ on the whole hypercube and $g(\br,\bs)=2$, the function
$t\mapsto g(t,r_2,\ldots,r_n;\bs)$ is affine on $[-1,1]$ and attains its
maximum $2$ at the interior point $t=r_1$. An affine function that attains
its maximum at an interior point of an
interval must be constant.
Hence $g$ does not depend on $r_1$, and in particular
$g(0,r_2,\ldots,r_n;\bs)=2$.
At $r_1=0$ we have $P=0$ and
\begin{equation}
g(0,r_2,\ldots,r_n;\bs)
= S-2M
= \prod_i s_i - s_1\prod_{i\ge2}\frac{r_i+s_i}{2}
= 2.
\end{equation}
Thus
\begin{equation}
s_1\Bigl(\prod_{i\ge2}s_i-\prod_{i\ge2}\frac{r_i+s_i}{2}\Bigr)=2.
\end{equation}
Since $|s_1|\le 1$ and both products lie in $[-1,1]$, the expression in parentheses has absolute value at most $2$. Equality forces $|s_1|=1$ and the two products must take opposite signs with maximum magnitude: one equals $+1$ and the other equals $-1$.
Both products therefore equal $\pm1$ and have opposite signs. Now a product of
numbers in $[-1,1]$ equals $\pm1$ only if every factor has modulus $1$, so
$(r_i+s_i)/2=\pm1$ and $s_i=\pm1$ for all $i\ge2$, which forces $r_i=s_i$ for
all $i\ge2$ and hence $\prod_{i\ge2}(r_i+s_i)/2=\prod_{i\ge2}s_i$---in
contradiction with the opposite signs just established.
Hence no interior point $r_1\in(-1,1)$ can attain $g=2$. Applying the same argument with the roles of $r$ and $s$ exchanged gives $s_i\in\{-1,1\}$ for all $i$. This proves (i).

At a vertex, write $P=\prod_i r_i$, $S=\prod_i s_i$, and
$M=\prod_i(r_i+s_i)/2$. If $M\ne0$, then every factor $(r_i+s_i)/2$ is
nonzero, which at a vertex forces $r_i=s_i$ for all $i$. Then $P=S=M$,
and $g=P+S-2M=0$, contradicting $|g|=2$. Hence $M=0$, i.e.\ $r_j=-s_j$
for some $j$, which is (iii). With $M=0$ we have $g=P+S$. Since
$|P|,|S|\le1$ and $|g|=2$, we must have $P=S=\pm1$ with the same sign,
which is (ii).
\end{proof}

The quantum value \eqref{eq:quantum} exceeds the classical maximum
$C_n^{\mathrm{cl}}=1/4$ of Theorem~\ref{thm:main} for all $n\ge 3$. The
quantum-classical gap is
\begin{equation}\label{eq:gap}
\Delta_n := C_n^Q - C_n^{\mathrm{cl}}
= \frac14 - 2^{-n},
\end{equation}
which increases monotonically with $n$ and saturates at $1/4$ as
$n\to\infty$. This rigorously confirms the observation in
Ref.~\cite{Bibak2024} that the discrepancy between classical and quantum
correlations grows with the number of parties.

\section{Beyond two branches: a branch-count hierarchy}\label{sec:branches}

The classical model \eqref{eq:pcl} contains exactly two product branches,
corresponding to the two source configurations (all clockwise, all
counterclockwise) that survive the postselection of one particle per party.
It is therefore natural to ask how the bound changes if a classical model is
allowed to be a mixture of $m$ product branches,
\begin{equation}\label{eq:mbranch}
p(\vec a)=\sum_{j=1}^{m}\gamma_j\prod_{i=1}^{n}p_i^{(j)}(a_i),
\qquad \gamma_j\ge0,\quad \sum_{j=1}^{m}\gamma_j=1,
\end{equation}
with local biases $r_i^{(j)}:=2p_i^{(j)}(0)-1\in[-1,1]$. Model \eqref{eq:pcl}
is the case $m=2$. Models with $m>2$ arise as soon as the postselection admits more than two
source configurations, each contributing one product branch, so that $m$
equals the number of surviving configurations. This happens, for instance,
in networks with additional sources or with several particles per source.
Equivalently, the $m$ branches can be described by a shared random variable
that takes $m$ values, as we discuss after Theorem~\ref{thm:branchcount}.

\begin{lemma}\label{lem:branch}
For every distribution of the form \eqref{eq:mbranch},
\begin{equation}\label{eq:branchformula}
C_n=\frac12\left|\sum_{j,k=1}^{m}\gamma_j\gamma_k\bigl(P_j-M_{jk}\bigr)\right|,
\qquad
P_j:=\prod_{i=1}^{n}r_i^{(j)},\quad
M_{jk}:=\prod_{i=1}^{n}\frac{r_i^{(j)}+r_i^{(k)}}{2}.
\end{equation}
\end{lemma}
\begin{proof}
By \eqref{eq:parity}, $E-O=\sum_j\gamma_jP_j$, while the diagonal sum
$\sum_{\ba}(-1)^{|\ba|}p(\ba)^2$ equals $\sum_{jk}\gamma_j\gamma_kM_{jk}$, by
exactly the same argument that led to \eqref{eq:diag}. Inserting both into
\eqref{eq:Cnrewrite}, and using $\sum_k\gamma_k=1$ to write
$\sum_j\gamma_jP_j=\sum_{jk}\gamma_j\gamma_kP_j$, yields
\eqref{eq:branchformula}.
\end{proof}

For $m=2$ formula \eqref{eq:branchformula} reduces to \eqref{eq:Cnexact}:
taking $\gamma_1=\gamma$, $\gamma_2=1-\gamma$, the terms with $j=k$ vanish
identically and
\begin{equation}
\sum_{j,k=1}^{2}\gamma_j\gamma_k\bigl(P_j-M_{jk}\bigr)=\gamma_1\gamma_2\bigl(P_1+P_2-2M_{12}\bigr)
=\gamma(1-\gamma)\Bigl(\prod_i r_i+\prod_i s_i-2\prod_i\frac{r_i+s_i}{2}\Bigr).
\end{equation}

\begin{theorem}\label{thm:branchcount}
For every distribution of the form \eqref{eq:mbranch} with $m$ product
branches,
\begin{equation}\label{eq:branchbound}
C_n\le\frac12\Bigl(1-\frac1m\Bigr).
\end{equation}
Moreover, over all such models with $m$ branches,
\begin{equation}\label{eq:branchsup}
\sup C_n=\frac12\Bigl(1-\frac{1}{\min(m,\,2^{n-1})}\Bigr).
\end{equation}
\end{theorem}

\begin{proof}
The functions $F:=\sum_{jk}\gamma_j\gamma_k(P_j-M_{jk})$ and $-F$ are
multilinear in the $mn$ bias parameters $r_i^{(j)}$, so by
Lemma~\ref{lem:multi} each attains its maximum at a vertex
$r_i^{(j)}\in\{-1,1\}$; hence $|F|$ does. At a vertex,
$r_i^{(j)}\in\{-1,1\}$ for every $i$ and $j$, so each factor
$(r_i^{(j)}+r_i^{(k)})/2$ takes one of the three values $+1$ (both
coordinates $+1$), $-1$ (both $-1$), or $0$ (one $+1$ and one $-1$). Hence
$M_{jk}=\prod_i(r_i^{(j)}+r_i^{(k)})/2$ vanishes whenever the branches $j$
and $k$ differ in at least one coordinate, and equals
$\prod_i r_i^{(j)}=P_j$ when the branches coincide. In either case
$P_j-M_{jk}\in\{0,P_j\}$, and since $|P_j|=1$ at a vertex, we have
\begin{equation}
|P_j-M_{jk}|\le 1\qquad\text{for all }j,k.
\end{equation}
Therefore, dropping the vanishing diagonal terms $P_j-M_{jj}=0$,
\begin{equation}
|F|
=\Bigl|\sum_{j\ne k}\gamma_j\gamma_k(P_j-M_{jk})\Bigr|
\le\sum_{j\ne k}\gamma_j\gamma_k|P_j-M_{jk}|
\le\sum_{j\ne k}\gamma_j\gamma_k
=1-\sum_{j=1}^{m}\gamma_j^2
\le1-\frac1m,
\end{equation}
where the first inequality is the triangle inequality, the second uses
$|P_j-M_{jk}|\le1$, and the last uses $\sum_j\gamma_j^2\ge1/m$. Hence
$C_n=\frac12|F|\le\frac12(1-1/m)$, which proves \eqref{eq:branchbound}.
When no two branches coincide at the vertex, $M_{jk}=0$ for $j\ne k$ and one
recovers the simpler form
$F=\sum_{j\ne k}\gamma_j\gamma_k P_j=\sum_j\gamma_j(1-\gamma_j)P_j$, which directly yields
$|F|\le 1-\sum_j\gamma_j^2\le 1-\frac{1}{m}$, consistent with the general bound.

For the ceiling \eqref{eq:branchsup}, consider first $m\le2^{n-1}$. Take $m$
distinct even-parity vectors with equal weights $\gamma_j=1/m$. Then $P_j=1$
for all $j$, the branches are pairwise distinct at the vertex so $M_{jk}=0$
for $j\ne k$, and $F=1-1/m$, attaining the bound. It remains to show that
for $m>2^{n-1}$ no larger value is possible. At a vertex, group the $m$ branches according to the bias vector
$r^{(j)}$ they reduce to: two branches belong to the same group if they
coincide at the vertex. Let $c\le m$ be the
number of groups, let $w_l$ be the total weight of the $l$-th group, and let
$P_l\in\{\pm1\}$ be its common product. For $j,k$ in the same group,
$M_{jk}=P_j$, so their contribution to $F$ vanishes; for $j,k$ in different
groups, $M_{jk}=0$. Hence
\begin{equation}
F=\sum_{l\ne l'}w_lw_{l'}P_l=\sum_{l=1}^{c}w_l(1-w_l)P_l.
\end{equation}
Split the groups into those with $P_l=+1$ and those with $P_l=-1$, with
total weights $\alpha$ and $\beta=1-\alpha$. Since each parity class contains
at most $2^{n-1}$ distinct vectors, there are at most $2^{n-1}$ groups with
$P_l=+1$, so $\sum_{P_l=+1}w_l^2\ge\alpha^2/2^{n-1}$ by Cauchy--Schwarz,
while $\sum_{P_l=-1}w_l^2\le\beta^2$. Then
\begin{equation}
F
=(2\alpha-1)+\sum_{P_l=-1}w_l^2-\sum_{P_l=+1}w_l^2
\le(2\alpha-1)+\beta^2-\frac{\alpha^2}{2^{n-1}}
=\alpha^2\Bigl(1-\frac{1}{2^{n-1}}\Bigr),
\end{equation}
and symmetrically $-F\le\beta^2(1-2^{-(n-1)})$. Hence
\begin{equation}
|F|\le\max(\alpha^2,\beta^2)\Bigl(1-\frac{1}{2^{n-1}}\Bigr)
\le1-\frac{1}{2^{n-1}}.
\end{equation}
Therefore $C_n=\frac12|F|\le\frac12(1-2^{-(n-1)})=\frac12-2^{-n}$ when
$m>2^{n-1}$. Equality requires all the weight to lie in one parity class,
that class to carry all $2^{n-1}$ distinct bias vectors (vertices) of that
parity class, and the weights to be equal; since $m>2^{n-1}$, the remaining
branches must carry zero weight, so the ceiling is attained by keeping the
surplus branches at zero weight.
This proves \eqref{eq:branchsup}.
\end{proof}

\begin{corollary}\label{cor:m2}
For $m=2$ Theorem~\ref{thm:branchcount} reproduces Theorem~\ref{thm:main},
$C_n\le\frac14$: equality needs $\gamma=\frac12$ together with
$|P_1+P_2-2M_{12}|=2$, i.e.\ conditions (i)--(iii) of
Proposition~\ref{prop:equality}.
Thus the bound of Ref.~\cite{Bibak2024} is the $m=2$ member of the
one-parameter family \eqref{eq:branchsup}.
\end{corollary}

\begin{corollary}\label{cor:quantumbranch}
The postselected quantum distribution is uniform over the \(2^{n-1}\)
even-parity outcomes. Each even-parity outcome corresponds to a
deterministic distribution---one in which every party outputs a fixed
value, hence a product distribution---so the quantum distribution is
exactly the equal-weight \(m=2^{n-1}\) model. Its witness
\begin{equation}\label{eq:quantumbranch}
C_n^Q=\frac12\Bigl(1-\frac{1}{2^{n-1}}\Bigr)=\frac12-2^{-n}
\end{equation}
saturates the ceiling \eqref{eq:branchsup} at \(m=2^{n-1}\). Consequently the
quantum-classical gap \eqref{eq:gap} is nothing but the gap between the branch
counts \(m=2\) and \(m=2^{n-1}\),
\begin{equation}
\Delta_n=\frac12\Bigl(1-\frac{1}{2^{n-1}}\Bigr)-\frac12\Bigl(1-\frac12\Bigr)
=\frac14-2^{-n}.
\end{equation}
For \(n=2\) one has \(2^{n-1}=2\), so the quantum distribution is itself a
two-branch model and no advantage remains: the degenerate case of Appendix~A
of Ref.~\cite{Bibak2024} is exactly the boundary case \(m_Q=m_{\mathrm{cl}}=2\).
\end{corollary}

Corollaries~\ref{cor:m2} and~\ref{cor:quantumbranch} give a precise reading
of the witness. The quantum value \(C_n^Q\) is the limit that the classical
model \eqref{eq:mbranch} can reach when the number of branches is increased
without bound. This does not weaken \(C_n\) as a witness of quantum
coherence: the ring network of Ref.~\cite{Bibak2024} fixes \(m=2\) through
its topology, and for \(m=2\) the classical bound is \(1/4\), strictly below
\(C_n^Q\) for $n\geq 3$.

The $m$ branches admit an equivalent information-theoretic description. Suppose the
parties share a common random variable $\lambda$ that takes $m$ values with
probabilities $\gamma_1,\dots,\gamma_m$, and that for each value $\lambda=j$
party $i$ follows a prearranged local response rule producing the
single-particle distribution $p_i^{(j)}$, independently of the other parties.
The joint distribution they generate is the mixture
$\sum_j\gamma_j\prod_i p_i^{(j)}$, i.e.\ exactly \eqref{eq:mbranch}, with
$\gamma_j$ the probability that the shared variable takes the value $j$. The
number of branches is thus the number of values of the shared variable, and
Theorem~\ref{thm:branchcount} supplies the universal ceiling
$C_n\le\frac12(1-1/m)$, which depends on $m$ alone and increases
monotonically with it. In operational form, an observed value
$C_n>\frac12(1-1/m)$ excludes every classical model whose shared variable has
at most $m$ values.

The bound \eqref{eq:branchbound} increases with \(m\), but this increase
does not continue without limit. If the classical model may use as many
branches as it likes, by \eqref{eq:branchsup} the classical supremum is
$\frac12\bigl(1-1/\min(m,2^{n-1})\bigr)$, which increases with $m$ only up to
$m=2^{n-1}$ and then saturates at the quantum value $C_n^Q=\frac12-2^{-n}$.
Indeed the postselected quantum distribution is itself the equal-weight
\(m=2^{n-1}\) mixture of deterministic product branches of
Corollary~\ref{cor:quantumbranch}, so at \(m=2^{n-1}\) the classical set
already contains the quantum value. For $m>2^{n-1}$ the loose bound
$\frac12(1-1/m)$ continues to rise, but it is no longer tight: the classical
supremum stays at $C_n^Q$.
Hence $C_n$ witnesses quantum coherence only relative to a bound on $m$:
without such a bound the classical set contains the quantum value and the
violation disappears. The network of Ref.~\cite{Bibak2024} supplies this
bound through its topology rather than by hand. Postselection retains only
the source configurations in which every party receives exactly one carrier;
in the ring these are the two orientations of the cycle, clockwise and
counterclockwise, so that $m=2$. The ceiling \eqref{eq:branchsup} is then the
classical value $1/4$ of Theorem~\ref{thm:main}, which the quantum value
exceeds by $\Delta_n=\frac14-2^{-n}$, the gap \eqref{eq:gap}. Had the topology
admitted more routings, the ceiling would rise accordingly and the same
observed value could be reproduced classically.

\section{Relation to nonlocality tests}
\label{sec:related}

This section places $C_n$ in the family of multilinear witnesses of
nonlocality theory. All three quantities considered here---the CHSH
operator $S_2$, the Svetlichny operator $S_N$, and the witness $C_n$---are
multilinear functions of their respective parameters. The witness $C_n$
is a nonlinear function of the probabilities, but Eq.~\eqref{eq:Cnexact}
expresses it as the multilinear function $g(\br,\bs)$ of the $2n$ bias
parameters $r_i,s_i\in[-1,1]$. The CHSH and Svetlichny operators, by
contrast, are multilinear in the measurement responses. For $S_2$, with
two measurements per party and deterministic responses
$A_0,A_1,B_0,B_1\in\{+1,-1\}$, the CHSH operator reads~\cite{CHSH1969}
\begin{equation}\label{eq:chsh}
S_2=A_0B_0+A_0B_1+A_1B_0-A_1B_1.
\end{equation}
For $S_N$, with two measurements $x_i\in\{0,1\}$ per party and
deterministic responses $A_i^{(x_i)}\in\{+1,-1\}$, the Svetlichny
operator reads~\cite{Svetlichny1987,Seevinck2002}
\begin{equation}\label{eq:svetlichny}
S_N=\sum_{\vec x\in\{0,1\}^N}\varepsilon_{\vec x}\,
A_1^{(x_1)}A_2^{(x_2)}\cdots A_N^{(x_N)},
\qquad \varepsilon_{\vec x}=(-1)^{k(k-1)/2},
\end{equation}
where $k$ is the number of components of $\vec x$ equal to $1$.

The crucial difference between these witnesses and $C_n$ lies in the
domain of their variables. In a fully local hidden-variable (LHV) model
the responses are deterministic, $A_i,B_j,A_i^{(x_i)}\in\{+1,-1\}$, so
$S_2$ and $S_N$ are functions defined on the vertices of a hypercube,
and their LHV bounds are simply their maxima over this vertex set. The
biases $r_i,s_i$, by contrast, are continuous and range over
$[-1,1]$, so the classical bound of $C_n$ requires first reducing $g$
to the vertices by Lemma~\ref{lem:multi} and then evaluating it there.
Although these extrema are all attained at vertices, determining the
extremum is a separate problem for each function. For $S_2$ the maximum
over the $2^4$ deterministic responses is $|S_2|=2$, which is the CHSH
bound. For $S_N$ the maximum over the $2^{2N}$ deterministic responses
is the tight bound
\begin{equation}\label{eq:svetlhv}
\max_{\mathrm{LHV}}|S_N|=2^{\lceil N/2\rceil},
\end{equation}
where \(\lceil N/2\rceil\) is the smallest integer not less than \(N/2\); the derivation
is given in Appendix~\ref{app:svet}. For $N=3$ the enumeration of the
$2^6$ vertices gives $\max|S_3|=4$, violated maximally by the
Greenberger--Horne--Zeilinger state~\cite{GHZ1989}. The LHV bound
\eqref{eq:svetlhv} must be distinguished from the Svetlichny bound
$2^{N-1}$, which is derived for models in which subsets of the parties
may share arbitrary, even nonlocal, resources. The two bounds coincide
at $N=3$, both being $4$, but for $N>3$ one has
$2^{\lceil N/2\rceil}<2^{N-1}$. For odd $N$ the LHV bound equals
$\sqrt{2^{N+1}}=2^{(N+1)/2}$, the known analytical upper bound proved
in Ref.~\cite{Xiang2025}; for even $N$ it is strictly smaller,
$2^{N/2}<\sqrt{2^{N+1}}$.

For $C_n$, Lemma~\ref{lem:multi} reduces $g$ to the vertices
$r_i,s_i\in\{\pm1\}$, where Lemma~\ref{lem:gbound} gives $|g|\le2$ and
hence $C_n\le1/4$ (Secs.~\ref{sec:lemma}). The
three witnesses thus share a common multilinear structure but differ in
their coefficient patterns and in the physical meaning of their
variables: the coefficients of $S_2$ and $S_N$ are the discrete signs
$\pm1$, whereas those of $g$, read off from \eqref{eq:g}, are not
restricted to $\pm1$; the variables of $S_2$ and $S_N$ are measurement
responses, whereas those of $C_n$ are biases of a classical mixture.
These differences are reflected in their quantum behaviour:
the maximum quantum value of \(S_2\) is \(2\sqrt2\), which
exceeds the classical bound \(2\); the Svetlichny inequality is violated by the
Greenberger--Horne--Zeilinger state; the witness \(C_n\) exceeds its
classical bound \(1/4\) for all \(n\ge3\); and the only case without a
quantum violation is the two-party witness \(C_2\), whose quantum value
\(1/4\) equals its classical bound.
Belonging to the same function class therefore does not imply the same
quantum behaviour.

\section{Conclusion}

We have given a complete analytical proof that the classical maximum is
exactly $1/4$ for all $n\ge 2$, settling the conjecture left open in
Ref.~\cite{Bibak2024}. The proof rests on the exact identity
\eqref{eq:Cnexact}, which expresses $C_n$ as a multilinear function of the
$2n$ bias parameters, together with the vertex-extremum property of
multilinear functions on a hypercube. This strategy is general and may be
applicable to other network witnesses with a similar finite-branch classical
structure. We have also characterized all classical distributions that
attain \(C_n=1/4\), and quantified the quantum advantage
$\Delta_n=1/4-2^{-n}$, showing that it grows monotonically with \(n\).

We have also extended the classical model from the two branches of
\eqref{eq:pcl} to an arbitrary number \(m\) of product branches,
as in \eqref{eq:mbranch}. In this
extended setting the witness turns out to count product branches: an
\(m\)-branch classical model is bounded by \(\frac12(1-1/m)\), and the
postselected quantum distribution is exactly the equal-weight
\(m=2^{n-1}\) model. The witness \(C_n\) therefore certifies quantum
coherence whenever the classical model is restricted to fewer than
\(2^{n-1}\) branches. For the ring network this restriction is supplied by
the topology itself: postselection retains exactly two source
configurations, the two orientations of the cycle, so that \(m=2\), and
the witness then certifies a branch-count advantage of
\(2^{n-1}\) over \(2\), i.e.\ from \(m=2\) to \(m=2^{n-1}\). This
branch-count reading is the conceptual content of the witness. Networks
with additional edge sources admit more configurations and hence
larger ceilings; whether such a network can still be violated quantumly is
a separate and largely open question.

Beyond the branch count, \(C_n\) belongs to a broader class of
multilinear witnesses that includes the CHSH and Svetlichny operators.
For all three the extremum is attained at a vertex, but determining its
value is a separate and nontrivial problem for each function. For \(C_n\),
whose variables are continuous biases, the vertex-extremum reduction
of Lemma~\ref{lem:multi} first reduces the
problem to the vertices, where the bound \(C_n\le1/4\) follows; for \(S_2\),
whose responses are already vertex-valued, direct enumeration gives
\(|S_2|=2\); and for \(S_N\), the maximum over the \(2^{2N}\)
deterministic strategies is the tight bound
\(\max_{\mathrm{LHV}}|S_N|=2^{\lceil N/2\rceil}\), derived
analytically in Appendix~\ref{app:svet}. The three functions differ in
their coefficient patterns and in the physical meaning of their
variables, and these differences are reflected in their quantum
behaviour: \(S_2\) and \(S_N\) are quantumly violated, \(C_n\) exceeds
its classical bound for all \(n\ge3\), and the only case without a
quantum violation is the two-party witness \(C_2\).

Interesting directions for future work include extending the analysis to
more general network topologies beyond the ring, deriving noise-robust
bounds for experimental implementations, and investigating whether the
witness can be used for device-independent randomness certification or
other information-processing tasks.

\appendix

\section{Tight local-hidden-variable bound for the Svetlichny operator}
\label{app:svet}

In this Appendix we derive the tight local-hidden-variable (LHV) bound
\begin{equation}\label{eq:svetlhvapp}
\max_{\mathrm{LHV}}|S_N|=2^{\lceil N/2\rceil}
\end{equation}
for the Svetlichny operator \eqref{eq:svetlichny}. In a fully LHV model
each response is deterministic, $A_i^{(x_i)}\in\{+1,-1\}$, so $S_N$ is
defined on the $2^{2N}$ deterministic strategies and it suffices to
evaluate $S_N$ on these strategies.

\subsection{Parametrization and expansion of the product over parties}

For each party $i\in\{1,\dots,N\}$, define
\begin{equation}
\alpha_i:=\frac{A_i^{(0)}+A_i^{(1)}}{2},\qquad
\beta_i:=\frac{A_i^{(0)}-A_i^{(1)}}{2}.
\end{equation}
Since $A_i^{(0)},A_i^{(1)}\in\{+1,-1\}$, the pair
$(\alpha_i,\beta_i)$ takes only the four values $(+1,0)$, $(-1,0)$,
$(0,+1)$, and $(0,-1)$; in particular, $\alpha_i\beta_i=0$ and
$\alpha_i^2+\beta_i^2=1$ for all $i$. Conversely, the responses are
recovered from $\alpha_i,\beta_i$ by
$A_i^{(0)}=\alpha_i+\beta_i$ and $A_i^{(1)}=\alpha_i-\beta_i$, which
can be written in the unified form
\begin{equation}\label{eq:Adecompunified}
A_i^{(x_i)}=\alpha_i+(-1)^{x_i}\beta_i,
\qquad x_i\in\{0,1\}.
\end{equation}

Fix a measurement-choice vector $\vec x=(x_1,\dots,x_N)\in\{0,1\}^N$.
Substituting \eqref{eq:Adecompunified} into the product of responses
gives
\begin{equation}\label{eq:productexpanded}
\prod_{i=1}^{N}A_i^{(x_i)}
=\prod_{i=1}^{N}\bigl(\alpha_i+(-1)^{x_i}\beta_i\bigr).
\end{equation}
Each of the $N$ factors is a sum of two terms, $\alpha_i$ and
$(-1)^{x_i}\beta_i$. Expanding the product amounts to choosing, for
every $i$, one of these two terms and multiplying the $N$ chosen terms
together. There are $2^N$ such choices. A choice is conveniently encoded
by collecting the indices $i$ for which the second term
$(-1)^{x_i}\beta_i$ has been chosen; the resulting set is a subset of
$\{1,\dots,N\}$, denoted by
\begin{equation}\label{eq:Ydef}
Y:=\bigl\{i\in\{1,\dots,N\}:\ \text{the second term }
(-1)^{x_i}\beta_i\text{ is chosen for factor }i\bigr\}.
\end{equation}
For $i\in Y$ the chosen term is $(-1)^{x_i}\beta_i$, while for
$i\notin Y$ the chosen term is $\alpha_i$. The contribution of this
choice to the expansion is therefore
\begin{equation}\label{eq:Ycontribution}
\Bigl(\prod_{i\in Y}(-1)^{x_i}\beta_i\Bigr)
\Bigl(\prod_{i\notin Y}\alpha_i\Bigr)
=
(-1)^{\sum_{i\in Y}x_i}
\Bigl(\prod_{i\in Y}\beta_i\Bigr)
\Bigl(\prod_{i\notin Y}\alpha_i\Bigr),
\end{equation}
where the sign factor has been collected in front. Summing over all
$2^N$ choices, that is, over all subsets $Y\subseteq\{1,\dots,N\}$,
yields
\begin{equation}\label{eq:productasYsum}
\prod_{i=1}^{N}A_i^{(x_i)}
=
\sum_{Y\subseteq\{1,\dots,N\}}
(-1)^{\sum_{i\in Y}x_i}
\Bigl(\prod_{i\in Y}\beta_i\Bigr)
\Bigl(\prod_{i\notin Y}\alpha_i\Bigr).
\end{equation}

\subsection{Evaluation and bound of $\hat h(Y)$}

Substituting \eqref{eq:productasYsum} into the definition
\eqref{eq:svetlichny} of $S_N$ gives
\begin{equation}\label{eq:SNexpand}
S_N=\sum_{\vec x\in\{0,1\}^N}\varepsilon_{\vec x}
\sum_{Y\subseteq\{1,\dots,N\}}
(-1)^{\sum_{i\in Y}x_i}
\Bigl(\prod_{i\in Y}\beta_i\Bigr)
\Bigl(\prod_{i\notin Y}\alpha_i\Bigr).
\end{equation}
Both sums are finite, so they may be interchanged:
\begin{equation}\label{eq:SNinterchange}
S_N=\sum_{Y\subseteq\{1,\dots,N\}}
\Biggl(
\sum_{\vec x\in\{0,1\}^N}
\varepsilon_{\vec x}\,(-1)^{\sum_{i\in Y}x_i}
\Biggr)
\Bigl(\prod_{i\in Y}\beta_i\Bigr)
\Bigl(\prod_{i\notin Y}\alpha_i\Bigr).
\end{equation}
Defining
\begin{equation}\label{eq:hhatdef}
\hat h(Y):=
\sum_{\vec x\in\{0,1\}^N}
\varepsilon_{\vec x}\,(-1)^{\sum_{i\in Y}x_i},
\end{equation}
we obtain the representation
\begin{equation}\label{eq:svetexpandapp}
S_N=
\sum_{Y\subseteq\{1,\dots,N\}}
\hat h(Y)
\Bigl(\prod_{i\in Y}\beta_i\Bigr)
\Bigl(\prod_{i\notin Y}\alpha_i\Bigr).
\end{equation}

The coefficient $\hat h(Y)$ depends on $Y$ only through its cardinality
$m:=|Y|$. To see this, group the vectors $\vec x$ in
\eqref{eq:hhatdef} according to their Hamming weight
$k=|\vec x|$, for which
$\varepsilon_{\vec x}=(-1)^{k(k-1)/2}$, and further according to the
number of components of $\vec x$ that equal one inside $Y$, that is,
$\ell:=|\vec x\cap Y|=\sum_{i\in Y}x_i$, for which
$(-1)^{\sum_{i\in Y}x_i}=(-1)^{\ell}$. For fixed $k$ and $\ell$, the
number of vectors $\vec x$ with $|\vec x|=k$ and $|\vec x\cap Y|=\ell$
is $\binom{m}{\ell}\binom{N-m}{k-\ell}$, since $\ell$ of the $k$ ones
must lie inside $Y$ and the remaining $k-\ell$ ones must lie outside
$Y$; we use the convention $\binom{n}{j}=0$ for $j<0$ or $j>n$.
Therefore
\begin{equation}\label{eq:hhatdouble}
\hat h(Y)=
\sum_{k=0}^{N}(-1)^{k(k-1)/2}
\sum_{\ell=0}^{N}
\binom{m}{\ell}\binom{N-m}{k-\ell}(-1)^{\ell}.
\end{equation}
The inner sum is the coefficient of $z^k$ in the polynomial
\begin{equation}\label{eq:Pz}
P(z):=(1-z)^{m}(1+z)^{N-m}.
\end{equation}
Denoting by $[z^k]P(z)$ the coefficient of $z^k$ in $P(z)$, we obtain
\begin{equation}\label{eq:hhatcoeff}
\hat h(Y)=
\sum_{k=0}^{N}(-1)^{k(k-1)/2}\,[z^k]P(z).
\end{equation}

The sequence $(-1)^{k(k-1)/2}$ is periodic with period four and admits
the representation
\begin{equation}\label{eq:symrep}
(-1)^{k(k-1)/2}
=\frac12\Bigl[(1-i)\,i^{k}+(1+i)\,(-i)^{k}\Bigr],
\qquad i^2=-1,
\end{equation}
as can be checked directly for $k=0,1,2,3$; both sides are periodic with
period four. Substituting into \eqref{eq:hhatcoeff} and using the
identity $\sum_{k}c_k c^{k}=P(c)$ for any polynomial
$P(z)=\sum_k c_k z^{k}$, we obtain
\begin{equation}\label{eq:hhatPi}
\hat h(Y)=
\frac12\bigl[(1-i)P(i)+(1+i)P(-i)\bigr].
\end{equation}
Inserting $P(i)=(1-i)^{m}(1+i)^{N-m}$ and
$P(-i)=(1+i)^{m}(1-i)^{N-m}$ yields
\begin{equation}\label{eq:hhatpolar}
\hat h(Y)=\frac12\Bigl[
(1-i)^{m+1}(1+i)^{N-m}
+(1+i)^{m+1}(1-i)^{N-m}
\Bigr].
\end{equation}
Writing $1-i=\sqrt2\,e^{-i\pi/4}$ and $1+i=\sqrt2\,e^{i\pi/4}$, the
two terms become
\begin{equation}\label{eq:polarterm1}
(1-i)^{m+1}(1+i)^{N-m}
=2^{(N+1)/2}e^{i\pi(N-2m-1)/4},
\end{equation}
\begin{equation}\label{eq:polarterm2}
(1+i)^{m+1}(1-i)^{N-m}
=2^{(N+1)/2}e^{-i\pi(N-2m-1)/4}.
\end{equation}
Substituting and using $e^{i\theta}+e^{-i\theta}=2\cos\theta$ gives the
closed form
\begin{equation}\label{eq:hhatclosed}
\hat h(Y)=
2^{(N+1)/2}\cos\!\left(\frac{\pi(N-2m-1)}{4}\right),
\qquad m=|Y|.
\end{equation}
From \eqref{eq:hhatclosed},
\begin{equation}\label{eq:hhatabs}
|\hat h(Y)|=
2^{(N+1)/2}
\left|\cos\!\left(\frac{\pi(N-2m-1)}{4}\right)\right|.
\end{equation}
If $N$ is odd, then $N-2m-1$ is even, so the argument of the cosine is
an integer multiple of $\pi/2$; the cosine takes only the values
$+1,0,-1$, and hence $|\hat h(Y)|\le 2^{(N+1)/2}$, with equality for
$m\equiv(N-1)/2\pmod 4$. If $N$ is even, then $N-2m-1$ is odd, so the
cosine has absolute value $\sqrt2/2$ for every $m$, and
$|\hat h(Y)|=2^{(N+1)/2}\cdot\sqrt2/2=2^{N/2}$. Both cases are
summarized by
\begin{equation}\label{eq:hhatboundapp}
|\hat h(Y)|\le 2^{\lceil N/2\rceil}.
\end{equation}

\subsection{Reduction to a single term}

Since $\alpha_i\beta_i=0$ for every $i$, exactly one of $\alpha_i$ and
$\beta_i$ is nonzero. Let
\begin{equation}\label{eq:Kdef}
K:=\bigl\{i\in\{1,\dots,N\}:\ \beta_i\neq0\bigr\}.
\end{equation}
Then $\alpha_i=\pm1$ and $\beta_i=0$ for $i\notin K$, while
$\alpha_i=0$ and $\beta_i=\pm1$ for $i\in K$. Consider a term of the sum
\eqref{eq:svetexpandapp} indexed by $Y\subseteq\{1,\dots,N\}$. If some
$i\in Y$ lies outside $K$, then $\beta_i=0$ and the factor
$\prod_{i\in Y}\beta_i$ vanishes. If some $i\in K$ lies outside $Y$,
then $\alpha_i=0$ and the factor $\prod_{i\notin Y}\alpha_i$ vanishes.
The term is therefore nonzero only if $Y\subseteq K$ and $K\subseteq Y$,
that is, only if $Y=K$. Hence all terms of \eqref{eq:svetexpandapp}
vanish except the one with $Y=K$, and
\begin{equation}\label{eq:SnonlyK}
S_N=\hat h(K)
\Bigl(\prod_{i\in K}\beta_i\Bigr)
\Bigl(\prod_{i\notin K}\alpha_i\Bigr).
\end{equation}
Since $|\beta_i|=1$ for $i\in K$ and $|\alpha_i|=1$ for $i\notin K$,
the product in \eqref{eq:SnonlyK} has modulus one, and
\begin{equation}\label{eq:SNhhatK}
|S_N|=|\hat h(K)|.
\end{equation}
Combining \eqref{eq:SNhhatK} with \eqref{eq:hhatboundapp} yields the
upper bound
\begin{equation}\label{eq:SNupperapp}
|S_N|\le 2^{\lceil N/2\rceil}.
\end{equation}

\subsection{Attainment of the bound}

It remains to exhibit a deterministic strategy that saturates
\eqref{eq:SNupperapp}. Choose $K\subseteq\{1,\dots,N\}$ with $|K|=\lfloor N/2\rfloor$, where
\(\lfloor N/2\rfloor\) is the largest integer not greater than \(N/2\),
and define the responses by
$A_i^{(0)}=-A_i^{(1)}=\beta_i\in\{+1,-1\}$ for $i\in K$, and
$A_i^{(0)}=A_i^{(1)}=\alpha_i\in\{+1,-1\}$ for $i\notin K$. Equivalently,
$\beta_i=\pm1$ and $\alpha_i=0$ for $i\in K$, and $\alpha_i=\pm1$ and
$\beta_i=0$ for $i\notin K$, so $\alpha_i\beta_i=0$ and
$\alpha_i^2+\beta_i^2=1$ are satisfied and the definition is a valid
deterministic LHV strategy. For this strategy, $Y=K$ is the only
nonvanishing term in \eqref{eq:svetexpandapp}, and by
\eqref{eq:SNhhatK} and \eqref{eq:hhatclosed},
\begin{equation}\label{eq:SNhhatKvalue}
|S_N|=|\hat h(K)|=
2^{(N+1)/2}\left|\cos\!\left(\frac{\pi(N-2|K|-1)}{4}\right)\right|.
\end{equation}
For $N$ odd, $|K|=(N-1)/2$ gives $N-2|K|-1=0$ and
$|S_N|=2^{(N+1)/2}=2^{\lceil N/2\rceil}$. For $N$ even, $|K|=N/2$
gives $|N-2|K|-1|=1$ and
$|S_N|=2^{(N+1)/2}\cdot\sqrt2/2=2^{N/2}=2^{\lceil N/2\rceil}$. In both
cases the bound \eqref{eq:SNupperapp} is attained.

Consequently
\begin{equation}\label{eq:svetlhvfinal}
\max_{\mathrm{LHV}}|S_N|=2^{\lceil N/2\rceil},
\end{equation}
which is the claim \eqref{eq:svetlhvapp}. For odd $N$ this bound
coincides with $\sqrt{2^{N+1}}=2^{(N+1)/2}$, the upper bound proved in
Ref.~\cite{Xiang2025}; for even $N$ it is strictly smaller,
$2^{N/2}<\sqrt{2^{N+1}}$. In either case
$2^{\lceil N/2\rceil}<2^{N-1}$ for $N>3$, so the tight LHV bound lies
strictly below the Svetlichny bound $2^{N-1}$ derived for models in
which subsets of the parties may share arbitrary, even nonlocal,
resources.

\bibliographystyle{elsarticle-num}

\bibliography{refs}

\end{document}